\documentclass[11pt]{article}
\usepackage[a4paper,margin=25mm]{geometry}
\usepackage[T1]{fontenc}
\usepackage[utf8]{inputenc}
\usepackage{lmodern}
\usepackage{microtype}
\usepackage{amsmath,amssymb}
\usepackage{booktabs}
\usepackage{tabularx}
\usepackage{graphicx}
\usepackage{xcolor}
\usepackage[numbers,sort]{natbib}
\usepackage[hidelinks]{hyperref}
\usepackage{xurl}
\usepackage{longtable}

\newcommand{\JBQ}{JadeBench-Q}
\newcommand{\K}{\texttt{ibm\_kingston}}
\newcommand{\F}{\texttt{ibm\_fez}}
\newcolumntype{Y}{>{\raggedright\arraybackslash}X}

\title{Measured quantum attack kernels on superconducting processors:\\
a pre-registered prediction study and its pairing with\\code-level cryptographic inventories}
\author{Aniket Mohan Tapre\\[2pt]
\small Hyperlative\\
\small \texttt{aniket@hyperlative.ai}}
\date{2026-12-21 (arXiv v2)}

\begin{document}
\maketitle

\begin{abstract}
\noindent
Migration away from quantum-vulnerable public-key cryptography is planned against published fault-tolerant resource
estimates, while hardware demonstrations of small Shor and Grover circuits are reported separately. We report a
pre-registered study that measures textbook-scale cryptographic kernels (Grover search, toy-cipher key search, order
finding, discrete logarithms) on two 156-qubit IBM Heron r2 processors on the free IBM Quantum Open Plan, and asks
whether their success can be predicted in advance. Over five rounds, 2026-12-17 to 2026-12-21 (271 seconds of processor
time; 274 circuit runs), each model was frozen, hashed and ML-DSA-65 signed before its test circuits existed, and every
outcome is reported. A Grover-trained model failed (20 of 28 runs within 0.05; 23 required). A calibration-informed
model passed twice on one day; its files were lost. A rebuilt model, v3, failed a fresh test (18 of 30; simulator 22)
when one processor drifted. A revision, v4, that rescales noise with in-job anchor circuits passed one fresh test (27 of
30; simulator 20). In a final paired round on 30 new runs on a calm day, v3 beat v4 under the pre-registered rule (27
against 25 of 30; MAE 0.0245 against 0.0315; simulator 20), so any drift-day benefit of anchors is unconfirmed. The data
do not change published estimates of when RSA-2048 or 256-bit elliptic curve keys could be attacked. We pair them with
code-level inventories through a migration deadline based on Mosca's inequality, applied to 100 popular open-source
repositories. Outside test, example and vendored paths, 106 uses of RSA, elliptic curve, Diffie-Hellman or DSA occur in
15 repositories, 61 of them in one; a single-annotator check found 47 of 50 sampled findings correct. Under illustrative
inputs, 64\% of these uses should start migrating now, a share set by their use mix, not by measured risk. We will
release \JBQ{} openly.
\end{abstract}

\section{Introduction}
\label{sec:intro}

Data encrypted today under RSA or elliptic curve key exchange can be recorded now and decrypted later, once a
cryptographically relevant quantum computer exists. Organisations therefore need to decide when each use of vulnerable
cryptography in their systems must be migrated. Mosca framed this as an inequality: if the time $x$ for which data must
stay confidential plus the time $y$ needed to migrate exceeds the time $z$ until a capable quantum computer exists, the
data are already at risk \cite{mosca2015,mosca2018}. Estimates of the machine needed for such an attack fell sharply in
2025 and 2026 \cite{gidney2025,babbush2026,chevignard2026,luo2026}, which shortens plausible values of $z$ without fixing
them.

Two bodies of evidence bear on this question and are usually reported apart. Fault-tolerant resource estimates state the
logical qubits, gate counts and physical error rates an attack would need. Hardware demonstrations run small instances
of Shor's \cite{shor1997} and Grover's \cite{grover1996} algorithms on present processors
\cite{vandersypen2001,lucero2012,martinlopez2012,monz2016,amico2019,skosana2021,figgatt2017,tenev2026}. Neither, on its own,
tells an engineer which line of code to change first. Code-level cryptographic inventories, increasingly expressed as a
cryptographic bill of materials (CBOM) in the CycloneDX standard \cite{ecma424}, answer the question of where vulnerable
cryptography is used, but not how close the threat is.

This paper makes three contributions, and states plainly what it does not show.

\paragraph{Revision note.}
v2: adds round 5, the final pre-registered hardware round (Section\nobreakspace\ref{sec:round5}), a paired comparison of the
frozen models v3 and v4 on 30 new runs on 2026-12-21. The abstract, the round summary, the processor time, the discussion
and the conclusion are updated to match. The kernel curves of Section\nobreakspace\ref{sec:curves} and the corpus scan of
Section\nobreakspace\ref{sec:corpus} are unchanged.

\paragraph{Contributions.}
\begin{enumerate}
  \item \textbf{Measurements.} We measure the success of textbook-scale cryptographic kernels on two IBM Heron r2
        processors, with the transpiled two-qubit gate count and the calibration in force for every run, and we
        summarise how quickly the algorithmic signal is lost with circuit size (Section\nobreakspace\ref{sec:curves}).
  \item \textbf{A pre-registered prediction record, including failures.} Over five rounds we froze, hashed and signed
        the model or models and the decision rule before each test, then ran fresh circuits once and scored them once.
        Two tests failed, two passed, and the files of one passing model were lost. A final paired round compared the
        last two models, and the simpler one was more accurate. We report all of them
        (Sections\nobreakspace\ref{sec:rounds} and\nobreakspace\ref{sec:round5}).
  \item \textbf{A pairing with code inventories, applied to a corpus.} We define how kernel measurements and published
        resource estimates can be attached to each finding in a code-level inventory, next to a migration deadline
        computed from Mosca's inequality, without letting hardware measurements set the threat horizon, and we apply it
        to 100 popular open-source repositories scanned at pinned commits under a selection rule fixed before scanning
        (Section\nobreakspace\ref{sec:pairing}).
\end{enumerate}

\paragraph{What this study does not show.}
The circuits are tiny, several are compiled using knowledge of the answer \cite{smolin2013}, and no real key is attacked.
The measurements do not move any published estimate of when RSA-2048 or 256-bit elliptic curve keys could be attacked, and
they must not be extrapolated across the fault-tolerance threshold, because error correction changes the regime. The
anchor-scaled model v4 passed a single fresh session, on circuits that are mostly new instances of known structures; in
the final paired round, on a day without drift, the calibration-only model v3 was more accurate than v4, and the drift
days for which v4 was designed did not recur, so its advantage is not established. The corpus scan describes where
quantum-vulnerable cryptography appears in code and how the resulting deadlines spread under illustrative inputs; it does
not validate the deadline score, and it reports no exploitable vulnerability.

\section{Related work}
\label{sec:related}

\paragraph{Fault-tolerant resource estimates.}
For RSA-2048, Gidney and Eker{\aa} estimated 20 million noisy qubits and 8 hours \cite{gidneyekera2021}. Gidney reduced
this to fewer than one million noisy qubits and less than a week, under a uniform gate error of 0.1\%, a square grid with
nearest-neighbour connections and a 1 microsecond surface code cycle; the highlighted parameter choice for 2048-bit moduli
uses 1,399 logical qubits and about $6.5 \times 10^{9}$ Toffoli gates per factoring \cite{gidney2025}. For 256-bit
elliptic curves over prime fields, logical-qubit estimates fell from at most 2,330 \cite{roetteler2017} and 2,124
\cite{haner2020} to 1,193 for P-256 with 22 runs of about $2^{38.98}$ Toffoli gates each \cite{chevignard2026} (the ePrint
abstract was corrected on 2026-06-04 to swap the P-224 and P-256 figures), to fewer than 1,200 logical qubits with fewer
than 90 million Toffoli gates, or fewer than 1,450 with fewer than 70 million, executable in minutes on fewer than half a
million physical qubits at a $10^{-3}$ physical error rate \cite{babbush2026}, and to 835 logical qubits \cite{luo2026}.
The last two are stated for secp256k1; Luo et al.\ compare against 1,098 for the earlier work, which is the pre-correction
figure. Litinski gives an active-volume design \cite{litinski2023}. For AES, Grover key search costs are estimated in
\cite{grassl2015,jaques2019}. Comparative cost benchmarks and trend forecasts appear in
\cite{gheorghiu2019,sevilla2020}.

\paragraph{Small Shor demonstrations.}
Order finding for $N = 15$ and $N = 21$ has been run on nuclear magnetic resonance, photonic, superconducting and trapped
ion platforms, including IBM processors \cite{vandersypen2001,lucero2012,martinlopez2012,monz2016,amico2019,skosana2021}.
Smolin, Smith and Vargo showed that circuits compiled with knowledge of the answer can appear to factor large numbers
\cite{smolin2013}; we label every compiled circuit as compiled. Semi-classical order finding with mid-circuit
measurement is shown in \cite{corcoles2021}. Yang and Markidis analysed when 680 noisy order-finding distributions from IBM
systems remain recoverable by classical post-processing \cite{yang2026}. A 5-bit elliptic curve key was recovered with a
Shor-style circuit on a 133-qubit IBM processor \cite{tippeconnic2025}, and Simon's algorithm recovered Even-Mansour
periods up to $N = 10$ on IBM hardware \cite{kim2026}.

\paragraph{Grover search and application benchmarks.}
Complete 3-qubit Grover search was shown on trapped ions \cite{figgatt2017}; noisy intermediate-scale implementations and
error suppression are studied in \cite{zhang2021,pokharel2022}; Grover success on three generations of IBM Heron
processors, with and without dynamical decoupling, is reported in \cite{tenev2026}. Application-oriented benchmarks of
success against circuit width and depth, including Grover and Shor kernels, are given in \cite{lubinski2023}, and capability
regions and volumetric benchmarks in \cite{proctor2022,cross2019}.

\paragraph{Inventories and risk scoring.}
CBOM is standardised within CycloneDX \cite{ecma424}. Multi-factor extensions of Mosca's inequality into risk scores have
been proposed \cite{grigaliunas2025} and reviewed after the recent estimate reductions \cite{baradziej2026}, and a static
analysis tool that ranks code findings with a quantum-aware score has been described \cite{shaw2026}. Empirical
studies of how open-source and mobile code uses cryptographic interfaces, mostly concerned with misuse rather than
quantum exposure, include \cite{egele2013,hazhirpasand2020}.

\paragraph{Position of this work.}
We do not claim the first hardware run of Grover or Shor kernels, nor the first inventory-based risk score. What we add is
an open benchmark of cryptographic kernels with raw counts and calibration, a pre-registered and signed prediction record
that keeps its failures, an explicit comparison of measured loss with the assumptions inside the estimates, and a pairing of
these measurements with inventory findings in which the hardware data inform the record but do not set the deadline. We
are not aware of earlier work that combines these elements, but the literature in this area is moving quickly.

\section{Benchmark: \JBQ{}}
\label{sec:bench}

\JBQ{} version 0.1 is a deterministic, hashed set of textbook-scale circuit builders written in Qiskit \cite{qiskit2024}.
No circuit acts on a real key. The families used on hardware are listed in Table\nobreakspace\ref{tab:families}.

\begin{itemize}
  \item \textbf{Grover search} on $n = 2$ to 5 qubits with one marked string and $k$ iterations. Success is the share of
        shots that return the marked string; chance is $2^{-n}$.
  \item \textbf{Toy-cipher key search}: Grover search for a 3-bit or 4-bit key that maps one known plaintext to one known
        ciphertext under a small reversible cipher (key addition, a Toffoli and CNOT mixing layer, and addition of the
        rotated key), using only pairs for which the key is unique. Success and chance are as for Grover search.
  \item \textbf{Order finding, compiled}: the modular multiplication is written as a permutation of a work register that
        labels the orbit of the multiplier, which requires the order in advance \cite{smolin2013}. Success means that the
        classical continued-fraction step returns the true order. In later rounds the gate content depends only on the
        order $r$ and the counting-register size, so the $N$ and $a$ labels of those circuits are nominal.
  \item \textbf{Order finding, semi-classical}: $N = 15$ with one recycled control qubit, mid-circuit measurement and
        classical feed-forward \cite{corcoles2021}.
  \item \textbf{Discrete logarithm} in the multiplicative group modulo a small prime ($p = 5$ to 17), with success when the
        classical post-processing step returns the logarithm.
\end{itemize}
For every rule the chance level $c$ is computed under the uniform output distribution, and the noiseless success
$P_{\mathrm{ideal}}$ is computed for the transpiled circuit itself. All quantum-to-answer steps that are classical
(continued fractions, discrete logarithm recovery, fitting and scoring) are described as classical.

\begin{table}[t]
\centering
\caption{Circuit runs used for fitting or testing in rounds 1 to 4, by family (244 runs; gate counts are transpiled two-qubit gates; 2026-12-17 and 2026-12-18, both processors; the 30 round-5 test runs are reported in Section\nobreakspace\ref{sec:round5}).
``Clearly above chance'' means that the lower end of the Wilson 95\% interval \cite{wilson1927} exceeds $c + 0.05$, counted
among runs with $P_{\mathrm{ideal}} - c > 0.05$. Descriptive; computed for this paper from the archived runs.}
\label{tab:families}
\small
\begin{tabularx}{\linewidth}{Yrrrr}
\toprule
Family & Runs & Two-qubit gates & Clearly above chance & Deepest such run \\
\midrule
Grover search & 89 & 0 to 777 & 62 of 73 & 647 \\
Toy-cipher key search & 73 & 0 to 461 & 61 of 65 & 461 \\
Order finding, compiled & 40 & 10 to 597 & 21 of 37 & 104 \\
Order finding, semi-classical & 12 & 367 to 1,256 & 0 of 12 & none \\
Discrete logarithm & 30 & 153 to 6,349 & 6 of 30 & 1,139 \\
\bottomrule
\end{tabularx}
\end{table}

\section{Methods}
\label{sec:methods}

\paragraph{Hardware and access.}
All hardware runs used IBM Quantum services \cite{ibmquantum} through the free Open Plan, with no paid plan. The
processors were \K{} (labelled K) and \F{} (labelled F), both 156-qubit IBM Heron r2 processors. Circuits used at most 9
active qubits. The software stack was Qiskit 2.6.3 and qiskit-ibm-runtime 0.52.1 \cite{qiskit2024}.

\paragraph{Execution.}
Circuits were transpiled with the preset pass manager at optimisation level 3 with a fixed transpiler seed against each
processor's current target. For static circuits in rounds 3 and 4, dynamical decoupling (XX sequences) was inserted
locally before prediction so that the predicted circuit was the submitted circuit, and runtime decoupling was switched
off; dynamic circuits ran without decoupling. No Pauli twirling was used in the analysed runs (arm A). Round 1 also ran a
twirled arm with readout calibration (arm B); those runs are archived and not analysed here. Round 1 used 1,000 shots per
circuit except 16 order-finding circuits, which used 2,000; all later rounds used 2,000 shots per circuit. Raw counts, submitted
circuits (QPY and OpenQASM 3), job metadata and the calibration snapshot of each run were archived outside the provider
with SHA-256 checksums.

\paragraph{Processor time.}
The study was capped at 300 seconds of quantum processor time on the free plan. Earlier use on the same instance,
including a 3 second pilot on 2026-12-07, accounted for 27 seconds. Round 1 used 103 seconds (16 jobs), the two round-2
sessions 25 seconds each, round 3 27 seconds and round 4 32 seconds: 239 of 300 seconds in total, matching the instance
usage record. Round 5, on 2026-12-21, used 32 seconds within a round cap of 45 seconds, which brings the study total to 271
of 300 seconds. Rounds 1 to 4 used 244 circuit runs for fitting or testing (Table\nobreakspace\ref{tab:families}) and round 5
added 30 test runs, 274 in total; unscored anchor circuits are not counted.

\paragraph{Models.}
Each model predicts the success share $P$ of one transpiled circuit on one processor.
\begin{itemize}
  \item \textbf{v1} (round 1) was fitted on Grover search runs only and used to predict the other families:
  \begin{equation}
  P = A\left[P_{\mathrm{ideal}}(\varepsilon)\, f^{g} + \left(1 - f^{g}\right) c\right] + (1 - A)\, c ,
  \end{equation}
  with $g$ the transpiled two-qubit gate count, $f$ an effective retention per two-qubit gate, $A$ a state preparation and
  measurement factor and $\varepsilon$ a coherent over-rotation of the Grover angle.
  \item \textbf{v2} (round 2) used the calibrated two-qubit error, idle load relative to $T_2$, readout fidelity and a
  per-processor scale, fitted on round-1 data; its functional form was chosen by leave-one-family-out cross-validation
  (92 of 124 round-1 runs within 0.05).
  \item \textbf{v3} (round 3) was rebuilt from the recovered raw data:
  \begin{equation}
  P = c + (P_{\mathrm{ideal}} - c)\, e^{-S}, \qquad
  S = s_{q}\,(a_2 E_2 + a_i E_{\mathrm{idle}} + a_1 E_1) + a_r E_{\mathrm{ro}} + a_{\mathrm{if}}\, n_{\mathrm{if}} + b_{\mathrm{fam}} ,
  \label{eq:v3}
  \end{equation}
  where $E_2$, $E_1$ and $E_{\mathrm{ro}}$ sum $-\ln(1 - e)$ over two-qubit gates, single-qubit pulses and measurements
  using the calibrated error $e$ of the qubits involved, $E_{\mathrm{idle}}$ sums scheduled idle time over $T_2$ for each
  active qubit, $n_{\mathrm{if}}$ counts feed-forward blocks, $s_q$ is 1 for K and fitted for F, and $b_{\mathrm{fam}}$
  are family offsets shrunk by a ridge penalty chosen by leave-one-family-out cross-validation. It was fitted by binomial
  maximum likelihood on the 184 arm-A runs of 2026-12-17.
  \item \textbf{v4} (round 4) keeps the form of Equation\nobreakspace\eqref{eq:v3}, refitted on all 214 arm-A runs of 2026-12-17 and
  2026-12-18, and multiplies $S$ by a per-processor, per-session scale $\lambda_q$:
  $P = c + (P_{\mathrm{ideal}} - c)\, e^{-\lambda_q S}$. The scale is estimated only from four unscored anchor circuits
  (Grover or toy-cipher key search with 100 to 600 two-qubit gates) run in the same job, by binomial maximum likelihood with
  a normal prior of mean 1 and standard deviation 0.5, bounded to $[0, 5]$. Test runs never enter $\lambda_q$. Model v4 is
  therefore a calibrated forecast that uses same-session measurements of separate circuits; its a priori version
  ($\lambda_q = 1$) was sealed and is reported as well.
\end{itemize}

\paragraph{Baselines.}
Each test was scored against a device-noise simulator built from the same-day calibration (depolarising and thermal
relaxation errors on gates, relaxation over scheduled idle periods from round 3 onward, and calibrated asymmetric readout
error, simulated with Qiskit Aer), a one-parameter model $P = c + (P_{\mathrm{ideal}} - c) f^{g}$ (``v-simple'', or v1 in
round 2), and chance. The simulator used on 2026-12-17 did not include idle relaxation and is therefore a weaker baseline
than the one used on 2026-12-18; the two are not comparable.

\paragraph{Pre-registration, sealing and signing.}
For every round the model, its fitted parameters, the seeded circuit draw rule, the execution settings, the baselines and
the pass rule were written into a pre-registration document before any test circuit was drawn \cite{nosek2018}. Its
SHA-256 hash was entered in an append-only study ledger and, from round 2 onward, the document was signed with ML-DSA-65
\cite{fips204} (OpenSSL 3.5.9; 3.5.10 in round 5). Before submission, the predictions for every test run, the transpiled circuits and the
calibration snapshots were hashed into a sealed manifest, which was also signed. Each test was then run once and scored
once by a script that refuses a second scoring; no run was dropped, replaced or re-run. For round 4 the pre-registration
has SHA-256 \texttt{34a9d1be\ldots c819}, the frozen model \texttt{76b5ef56\ldots 09e4} and the sealed predictions
\texttt{15a363fc\ldots 36b9}; the signing public key has SHA-256 \texttt{a53d0f7e\ldots 2239}. We re-verified the round-3 and
round-4 pre-registration signatures and the round-4 analysis signature against that key on 2026-12-18. For round 5 the
pre-registration has SHA-256 \texttt{b5b5d30b\ldots 6b3d}, the sealed predictions \texttt{562fcfb3\ldots fa59} and the
signed analysis \texttt{6bd177ea\ldots c048}; the round-5 pre-registration and analysis signatures were verified against
the same key on 2026-12-21. Full hashes are listed in the released package.

\paragraph{Pass rule.}
Measured success is the success share of the raw counts with no readout correction. From round 2 onward a model passed
only if at least 24 of 30 test runs (80\%) had an absolute error of 0.05 or less and, as written in the round-3 and round-4
pre-registrations, the mean absolute error (MAE) was 0.05 or less. Round 1 required at least 23 of its 28 held-out runs
within 0.05. Round 5 compared two frozen models with a paired winner rule instead of a pass rule
(Section\nobreakspace\ref{sec:round5}). Success shares carry Wilson 95\% intervals \cite{wilson1927}; at 2,000 shots the half-width is at most 0.022.

\section{Results}
\label{sec:results}

\subsection{Measured kernel curves}
\label{sec:curves}

\begin{figure}[t]
\centering
\includegraphics[width=0.92\linewidth]{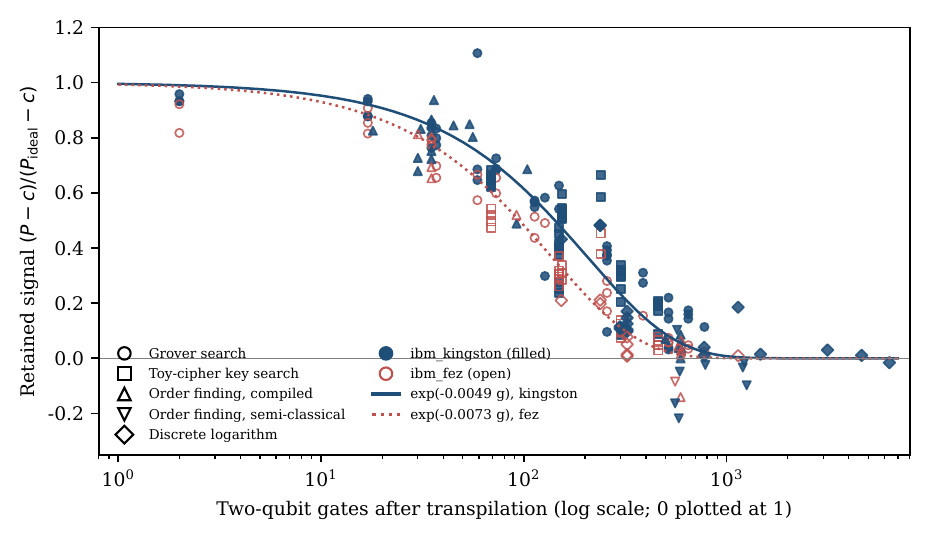}
\caption{Retained algorithmic signal against transpiled two-qubit gate count for all runs with
$P_{\mathrm{ideal}} - c \geq 0.15$ (200 runs, 2026-12-17 and 2026-12-18). Filled markers: \K{}; open markers: \F{}. Lines
are descriptive one-parameter exponential fits. Values below zero are runs measured below chance.}
\label{fig:retention}
\end{figure}

Figure\nobreakspace\ref{fig:retention} shows, for every run with $P_{\mathrm{ideal}} - c \geq 0.15$, the share of the ideal signal
above chance that survived on hardware, against the transpiled two-qubit gate count. A one-parameter exponential fitted to
these points (descriptive, not pre-registered) gives a lumped loss of about 0.49\% per two-qubit gate on K and 0.73\% on F,
so that half of the signal is lost after about 140 and 95 two-qubit gates respectively. The one-parameter baseline refitted
on the 214 runs gives a retention of $f = 0.99478$, a lumped loss of 0.52\% per gate. For comparison, the median calibrated
error of the two-qubit gates on the qubits these circuits used was 0.15\% (0.14\% on K, 0.18\% on F). The lumped figure
includes idling, single-qubit and readout error and is not the same quantity as a component gate error.

Table\nobreakspace\ref{tab:families} summarises where the signal remains clearly above chance. Grover search and toy-cipher key search
keep a clear signal up to several hundred two-qubit gates. Compiled order finding is clearly above chance only up to about
one hundred gates. Semi-classical order finding for $N = 15$ (367 to 1,256 gates) was never clearly above chance, and only 6
of 30 discrete logarithm runs were, the deepest with 1,139 gates; the largest discrete logarithm circuits (modulo 17, up to
6,349 gates) returned chance-level output.

\subsection{Pre-registered prediction rounds}
\label{sec:rounds}

\begin{figure}[t]
\centering
\includegraphics[width=0.95\linewidth]{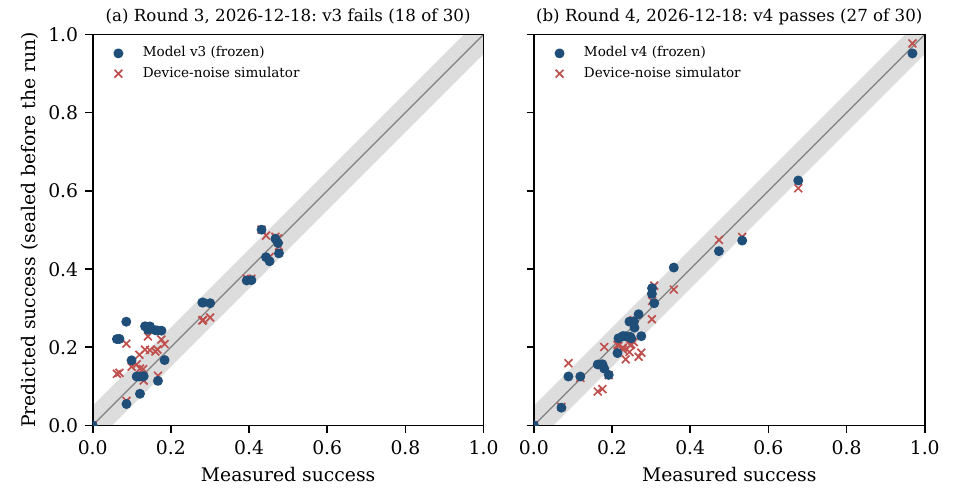}
\caption{Sealed predictions against measured success for the two fresh tests of 2026-12-18. The grey band is the pass
tolerance of 0.05. (a) Round 3, model v3 (18 of 30 within 0.05) and the simulator (22 of 30). (b) Round 4, model v4 (27 of
30) and the simulator (20 of 30).}
\label{fig:pred}
\end{figure}

Table\nobreakspace\ref{tab:rounds} lists every test in order; round 5 is described in Section\nobreakspace\ref{sec:round5}. Figure\nobreakspace\ref{fig:pred} shows the two tests of 2026-12-18.

\begin{table}[t]
\centering
\caption{All pre-registered prediction tests. ``Within'' is the number of test runs predicted within 0.05 of the measured
success; round 1 needed 23 of 28, rounds 2 to 4 needed 24 of 30, and round 5 applied a paired winner rule. n.r.: not recovered. Rounds are separate tests and are not pooled. Sources: round-3 to round-5 result reports and signed analyses;
rounds 1 and 2 from the study records of 2026-12-17 (see Section\nobreakspace\ref{sec:lost}).}
\label{tab:rounds}
\footnotesize
\begin{tabularx}{\linewidth}{@{}llllrY@{}}
\toprule
Round & Date & Model, fit data & Result (within 0.05) & MAE & Baselines on the same runs (within 0.05) \\
\midrule
1 & 2026-12-17 & v1, Grover runs & \textbf{Fail}, 20 of 28 & n.r. & not recoverable \\
2, session 1 & 2026-12-17 & v2, round 1 & \textbf{Pass}, 26 of 30 & 0.0305 & simulator 7; v1 21; chance 8 \\
2, session 2 & 2026-12-17 & v2, round 1 & \textbf{Pass}, 25 of 30 & 0.0322 & simulator 11; chance 4 \\
3 & 2026-12-18 & v3, 184 runs & \textbf{Fail}, 18 of 30 & 0.0528 & simulator 22; v-simple 21; chance 10 \\
4 & 2026-12-18 & v4, 214 runs & \textbf{Pass}, 27 of 30 & 0.0227 & simulator 20; v-simple 21; chance 9; v4 a priori 22; frozen v3 28 \\
5 & 2026-12-21 & v3, frozen & \textbf{Wins}, 27 of 30 & 0.0245 & simulator 20; v-simple 21; chance 10 \\
 & & v4, frozen & 25 of 30 & 0.0315 & v4 a priori 21 \\
\bottomrule
\end{tabularx}
\end{table}

\paragraph{Round 1: failure of a Grover-trained model.}
Model v1, fitted on Grover search only, predicted 20 of 28 held-out runs of the other families within 0.05 against a
required 23. The measured curves stand as measurements; the model did not transfer across families. A simulator dry run
before the study had predicted all 28 within 0.05 on a bundled noise model, which illustrates how much more optimistic such
models can be than hardware.

\paragraph{Round 2: two passes that can no longer be audited.}
Model v2 passed two sessions on 2026-12-17: 26 of 30 (MAE 0.0305) and 25 of 30 (MAE 0.0322). These results are narrow: the
test circuits were new instances of structures seen in training, run on the same processors on the same day, and
leave-one-family-out cross-validation for new families reached 74\%. The v2 code, fitted parameters, pre-registrations,
signed bundles and analyses were subsequently lost (Section\nobreakspace\ref{sec:lost}).

\paragraph{Round 3: a rebuilt model fails.}
Model v3 was fitted only on the recovered raw data of 2026-12-17. Its leave-one-session-out checks on those data were
strong (for example 53 of 60 on the two round-2 sessions when fitted on round 1 only), but these reuse data the study had
already seen. On a fresh session it predicted 18 of 30 runs within 0.05 (MAE 0.0528, bias $+0.033$), below both the
simulator (22 of 30) and v-simple (21 of 30). The misses were concentrated in deep Grover search and 4-bit key search on K,
where v3 expected 15\% to 27\% and the processor delivered 6\% to 18\%. For example, the 5-bit Grover circuit with four
iterations (517 two-qubit gates) measured 6.2\% and 6.9\%, against 17.0\% and 19.2\% for structurally identical circuits the
day before, although the reported two-qubit error on the chosen qubits was slightly lower.

\paragraph{Diagnosis.}
Using the simulator built from each run's own calibration as a reference, we computed for runs with at least 100 two-qubit
gates the implied extra decay per unit of calibrated two-qubit error. On K its median was $-0.73$, $-1.15$ and $-0.75$ in the
three sessions of 2026-12-17 (better than calibration implied) and $+1.67$ on the morning of 2026-12-18 (worse), consistent
across families within the session. Processor F was stable (medians $+0.16$ to $+0.66$). Round 3 therefore failed because of
a session-level drift of one processor that calibration data did not reveal and that behaved largely as one shared factor
per session.

\paragraph{Round 4: an anchor-scaled model passes one fresh test.}
Model v4 was chosen before the run by a criterion declared in advance: among four fixed candidates, a qualifying candidate
had to beat both refitted v3 and the simulator on pooled share and MAE in leave-one-round-out validation and match the
simulator on held-out round 3 (Table\nobreakspace\ref{tab:loro}). Only v4 qualified, with a small margin over v3 (80.5\% against
79.2\%); we judged a pass to be roughly even odds. On 30 fresh runs (24 on K, 6 on F, all five families, every earlier
parameter set excluded) v4 predicted 27 within 0.05 (MAE 0.0227, bias $-0.0067$) and passed. The measured anchor scales were
$\lambda_K = 0.832$ and $\lambda_F = 0.869$; fitted descriptively on earlier sessions, $\lambda_K$ had been 0.86, 0.92 and
0.86 on 2026-12-17 and 1.70 in round 3. All three misses were under-predictions (by 5.0, 6.0 and 6.2 percentage points).

\begin{table}[t]
\centering
\caption{Leave-one-round-out validation before round 4 (four sessions; v3 and v-simple refitted per fold; anchors emulated
inside the held-out session over 200 seeded draws). The last column is the share within 0.05 on held-out round 3. Run once, after the selection criterion was declared.}
\label{tab:loro}
\small
\begin{tabularx}{\linewidth}{@{}Yrrr@{}}
\toprule
Method & Pooled within 0.05 & Pooled MAE & Round 3 held out \\
\midrule
v4 (candidate B, chosen) & 80.5\% & 0.0283 & 80\% \\
v3, refitted & 79.2\% & 0.0322 & 70\% \\
Device-noise simulator & 75.7\% & 0.0339 & 75\% \\
Candidate A (simulator base, anchor decay, prior) & 77.6\% & 0.0326 & 91\% \\
Candidate A0 (as A, no prior) & 77.3\% & 0.0327 & 89\% \\
Candidate C (simulator base, no anchors) & 74.6\% & 0.0389 & 53\% \\
v-simple, refitted & 72.6\% & 0.0372 & 78\% \\
Chance & 36.1\% & 0.1804 & 40\% \\
\bottomrule
\end{tabularx}
\end{table}

Three qualifications apply. First, the frozen v3 model, which had failed in round 3, scored 28 of 30 (MAE 0.0241) on the
round-4 runs, one more than v4: K behaved close to its level of 2026-12-17, the regime v3 was fitted on. Round 4 shows that
v4 passes and beats the simulator; it does not show that v4 is better than v3 on a stable day, which round 5 tested
directly. Second, the a priori v4
($\lambda_q = 1$) scored 22 of 30 (MAE 0.0393) and would have failed the count criterion, so the pass depends on the
same-session anchors. Third, seven of the 30 runs had a v4 prediction less than 0.02 above chance (among them two discrete logarithms
modulo 17, two semi-classical order findings, and a degenerate order-finding circuit drawn on both processors whose ideal
and chance success are both zero), where any sensible method scores; on the 23 informative runs v4 had 20 within 0.05, v3 21, the simulator 14, v-simple 14 and chance 2. By
family, v4 was within 0.05 on 5 of 5 discrete logarithms, 7 of 9 Grover searches, 4 of 5 compiled and 2 of 2 semi-classical
order findings, and 9 of 9 key searches; by processor, 22 of 24 on K and 5 of 6 on F.

\paragraph{Deviations.}
In rounds 3 and 4 the final prediction stage ran as a detached process because some circuits exceeded a 120 second command
limit; the computation was unchanged and the sealed manifest hashes its outputs. In round 4, five step times in the working
log were first written as estimates and corrected to file modification times before the freeze; the order of freeze, seal
and submission is fixed by the ledger. After scoring, an import accidentally re-ran the deterministic validation and
rewrote its results file with a new timestamp; the file was restored byte for byte to its frozen hash. In round 3, the
model bounds were widened once on fit data before freezing. None of these changed a prediction or a score.

\subsection{Lost files and recovered data}
\label{sec:lost}

After round 2, the working folder of the study reverted to its state of 2026-12-07. The v2 code, its fitted parameters, the
v1 and v2 pre-registrations, the signed bundles, the round-1 and round-2 analyses and the ledger entries of 2026-12-17 were
lost. The v2 model cannot be re-run or audited, and its two passes rest on the record delivered on 2026-12-17. On 2026-12-18
all 27 jobs of the instance from 2026-12-04 to 2026-12-17 were downloaded again from the provider's job records (counts,
submitted circuits, options, metrics and the calibration at run time) and archived with checksums. The 60 round-2 test runs
matched the delivered record one to one in measured success, two-qubit gate count and ideal success. The round-1 and
round-2 figures in Table\nobreakspace\ref{tab:rounds} are therefore taken from the study records of 2026-12-17; the round-1 baseline
comparison and MAE could not be recovered. A second copy of the study folder has since been kept.

\subsection{Round 5: final paired comparison of v3 and v4}
\label{sec:round5}

\paragraph{Design.}
Round 4 could not separate the anchor-scaled model v4 from the calibration-only model v3, and the case for v4 rests on
days when a processor drifts from its calibration. Round 5, the final hardware round of the study, compared the two frozen
models on the same fresh runs. Neither model was refitted or changed. The pre-registration fixed, before any round-5 circuit
was drawn, the draw rule, the anchor circuits, the execution settings of round 4, the primary endpoint, the rule that names
the winner (including a tie rule), the secondary endpoints and a definition of a drift day. With $\Delta C$ the count within
0.05 of v4 minus that of v3 and $\Delta M$ the MAE of v3 minus that of v4, v4 wins if $\Delta C \geq 0$, $\Delta M > 0$ and
either $\Delta C \geq 2$ or $\Delta M \geq 0.005$; v3 wins under the mirror condition; every other outcome is a tie. A
processor was declared drifting if the scale fitted to its four anchors without the prior fell below 0.70 or above 1.30.
The stated expectation, not a rule, was a v4 win on a drift day and a likely tie on a calm day.

The seeded draw gave 30 new test runs, 24 on K and 6 on F, from all five families, with every parameter set run on
hardware before excluded. Only three unused compiled order-finding contents remained, so that stratum had 3 runs on K
instead of 4 and Grover search 8 instead of 7, as declared in advance. Four unscored anchor circuits per processor ran in
the same jobs. The predictions of both models and the baselines were sealed and signed before submission; three jobs were
submitted once on 2026-12-21, used 32 seconds of processor time and returned all 30 runs, which were scored once.

\paragraph{Result.}
The session was not a drift day: the anchor scales were 0.872 on K and 1.228 on F, inside the calm band, close to the round-4
values on K (0.83) and higher on F (0.87 in round 4). Model v3 predicted 27 of 30 runs within 0.05 (MAE 0.0245) and v4 25 of
30 (MAE 0.0315), so $\Delta C = -2$ and $\Delta M = -0.0070$, and v3 wins under the pre-registered rule
(Table\nobreakspace\ref{tab:round5}). Paired descriptive statistics, which do not change the verdict, point the same way: v4
was closer than v3 on 9 runs and further on 18; the Wilcoxon signed-rank test on the paired absolute errors gave $p = 0.0049$;
2 runs were within 0.05 for v3 only and none for v4 only (exact McNemar $p = 0.50$). Under the same rule each model beat the
device-noise simulator (20 of 30, MAE 0.0337) and v-simple (21 of 30, MAE 0.0491); the exact McNemar $p$ against the simulator
was 0.039 for v3 and 0.180 for v4. Both models would also have met the absolute criterion of rounds 2 to 4 (24 of 30 and MAE
0.05 or less); the simulator would not.

\begin{table}[t]
\centering
\caption{Round 5, 2026-12-21: the same 30 fresh test runs (24 on K, 6 on F), scored once. Not a drift day (anchor scales
0.872 on K, 1.228 on F; drift band below 0.70 or above 1.30). The winner rule compares v3 and v4 only; the other rows are
reported for reference. Bias is predicted minus measured.}
\label{tab:round5}
\small
\begin{tabularx}{\linewidth}{@{}Yrrr@{}}
\toprule
Method & Within 0.05 & MAE & Bias \\
\midrule
Model v3 (frozen in round 3), winner under the rule & 27 of 30 & 0.0245 & $-0.0106$ \\
Model v4 (frozen in round 4, anchor-scaled) & 25 of 30 & 0.0315 & $-0.0189$ \\
Device-noise simulator, same-day calibration & 20 of 30 & 0.0337 & $-0.0195$ \\
v-simple (gate-count model) & 21 of 30 & 0.0491 & $-0.0314$ \\
v4 a priori, $\lambda_q = 1$ (reference) & 21 of 30 & 0.0400 & $-0.0298$ \\
Chance & 10 of 30 & 0.1356 & $-0.1281$ \\
\bottomrule
\end{tabularx}
\end{table}

\paragraph{Where v4 lost.}
On K, v3 was within 0.05 on 22 of 24 runs (MAE 0.0251) and v4 on 20 (MAE 0.0300); the simulator had 14 (MAE 0.0382). On F
both models had 5 of 6 within 0.05, but the MAE of v4 was 0.0376 against 0.0220 for v3, and the simulator had 6 of 6 (MAE
0.0160). The four F anchors disagreed with each other: measured against the simulator, the two toy-cipher key search anchors
ran 0.055 and 0.093 below it and the two Grover anchors 0.019 and 0.017 above it, so the F scale was pulled up by two anchors
and lowered the v4 predictions on F. Every miss of either model was an under-prediction. v3 missed three runs (a 4-qubit
Grover search with four iterations and a 4-bit key search, both on K, and compiled order finding with $r = 4$ on F); v4
missed those three and two more (a second 4-bit key search and compiled order finding with $r = 4$, both on K). By family,
v3 and v4 were within 0.05 on 9 and 9 of 10 Grover searches, 8 and 7 of 9 key searches, 3 and 2 of 4 compiled and 2 and 2 of
2 semi-classical order findings, and 5 and 5 of 5 discrete logarithms. These breakdowns are descriptive and small.

\paragraph{What round 5 shows.}
On a calm day the anchor scaling did not help, and here it cost accuracy; the calibration-only v3 was the more accurate model,
as it was on the round-4 runs (28 against 27 of 30). The argument for v4 rests on drift days such as the morning of
2026-12-18, on which v3 failed, and round 5 did not provide one, so the benefit of v4 on drift days has not been tested on
fresh hardware data. Across the study no single model has been shown to be the best under all conditions. The round is not
pooled with any earlier round.

\paragraph{Deviations.}
As in rounds 3 and 4, the prediction stage ran as a detached process because of a 120 second command limit; the computation
was unchanged and is sealed by hash. One working-log line for the transpilation step was written when the prediction stage
was launched, after transpilation had finished. Neither changed a prediction or a score. With round 5 the hardware rounds of
the study are complete; 29 of the 300 seconds remain unused.

\section{Distance to the assumptions behind published estimates}
\label{sec:gap}

Table\nobreakspace\ref{tab:gap} places the measured quantities next to the assumptions inside current estimates. The comparison is one
of kind as much as of size. The estimates assume error-corrected logical qubits built from physical qubits with a uniform
gate error of about $10^{-3}$; our runs use no error correction, and the measured lumped loss per two-qubit gate (about
$5 \times 10^{-3}$) mixes gate, idling and readout error. The median calibrated two-qubit error of the qubits we used
(about $1.5 \times 10^{-3}$) is close to the assumed component error, but the circuits we can run with a clear signal mostly
stop at a few hundred two-qubit gates (the deepest had 1,139) on at most 9 active qubits, against billions of logical Toffoli gates on more than a
thousand logical qubits for RSA-2048. We do not convert this into a date: crossing the fault-tolerance threshold changes
how error scales with size, so the measured curve cannot be extrapolated, and projections to real key sizes come only from
the cited estimates.

\begin{table}[t]
\centering
\caption{Published requirements against what was measured in this study. Requirements are quoted from the cited works
under their own assumptions; measured values are from Section\nobreakspace\ref{sec:curves}.}
\label{tab:gap}
\small
\begin{tabularx}{\linewidth}{lY}
\toprule
Quantity & Value \\
\midrule
RSA-2048 \cite{gidney2025} & 1,399 logical qubits, about $6.5 \times 10^{9}$ Toffoli gates; fewer than one million noisy
qubits at 0.1\% uniform gate error, 1 microsecond cycle; less than a week \\
256-bit ECDLP, P-256 \cite{chevignard2026} & 1,193 logical qubits; 22 runs of about $2^{38.98}$ Toffoli gates \\
256-bit ECDLP, secp256k1 \cite{babbush2026} & fewer than 1,200 logical qubits and fewer than $9 \times 10^{7}$ Toffoli gates
(or fewer than 1,450 and $7 \times 10^{7}$); fewer than $5 \times 10^{5}$ physical qubits at $10^{-3}$; minutes \\
256-bit ECDLP, prime field \cite{luo2026} & 835 logical qubits \\
\midrule
Measured, this study & no error correction; at most 9 active qubits; lumped loss about 0.5\% per two-qubit gate (0.49\%
on K, 0.73\% on F); half of the signal lost after about 95 to 140 two-qubit gates; deepest run clearly above chance 1,139
two-qubit gates (a discrete logarithm modulo 13); median calibrated two-qubit error 0.15\% \\
\bottomrule
\end{tabularx}
\end{table}

\section{Pairing measurements with code-level inventories}
\label{sec:pairing}

\paragraph{Inventory input.}
A code-level scanner produces, for each use of cryptography in a repository, a finding with its algorithm and parameter
(for example RSA-2048 or ECDH over P-256), its use (key exchange, key transport, signature, data at rest) and its location,
expressed as a CBOM \cite{ecma424}. The method below is independent of which scanner produced the inventory. Apart from the
single-annotator precision check in Section\nobreakspace\ref{sec:corpusresults}, we make no claim about the detection accuracy of any
scanner.

\paragraph{Deadline.}
Each finding $i$ is assigned an algorithm class (broken by Shor-type algorithms, weakened by Grover-type search, or not known
to be affected), a confidentiality or validity period $x_i$, an estimated migration time $y_i$ and an exposure weight $w_i$.
The threat horizon $z$ is supplied by the user as a band $[z_{\mathrm{low}}, z_{\mathrm{high}}]$ with a central value, taken
from published estimates and the user's own judgement. For a finding in the Shor-broken class, the slack is
$s_i = z - (x_i + y_i)$ and migration must start by the analysis date plus $s_i$; a negative slack means the finding is
already exposed to harvest-now-decrypt-later collection. A scalar urgency is
\begin{equation}
U_i = w_i \Pr\left[x_i + y_i > Z\right], \qquad Z \sim \mathrm{Uniform}[z_{\mathrm{low}}, z_{\mathrm{high}}] ,
\end{equation}
which reduces to Mosca's inequality when the band has zero width \cite{mosca2015}. For signature uses, $x$ is read as the
period over which a forged signature would still be accepted rather than a confidentiality period. Grover-type attacks are
treated separately because their published costs \cite{grassl2015,jaques2019} scale differently from Shor-type attacks; this
paper does not set a horizon for them.

\paragraph{Role of the hardware measurements.}
Each finding is linked to the kernel family that would attack it (order finding for RSA, discrete logarithm for elliptic
curves and finite-field Diffie-Hellman, Grover key search for symmetric keys). The record of the finding carries, next to its
deadline, the measured status of that family on present hardware (Table\nobreakspace\ref{tab:families}) and the published requirement
for a full-size attack (Table\nobreakspace\ref{tab:gap}). The measurements document the distance that remains; they do not set $z$ and
do not enter $U_i$. This separation is deliberate: the present data cannot support a date, and the hardware data were
collected for research only.

\subsection{Corpus scan of 100 repositories}
\label{sec:corpus}

\paragraph{Selection.}
The study plan foresaw a scan of 100 public repositories under permissive licences. A protocol fixing the selection rule,
the scanner, the filters, the algorithm classes, the deadline inputs and the precision check was written and hashed
(SHA-256 \texttt{e9e71895\ldots 4172}) before the candidate list was drawn. The rule, applied by a script to one snapshot of
the GitHub search interface on 2026-12-18 at 18:04 IST, takes the most starred repositories whose primary language is
Python, Java, Go or JavaScript (13 each) or TypeScript, C, C++ or C\# (12 each), with more than 1,000 stars, that are not
forks, are not archived, carry an MIT, Apache-2.0, BSD-2-Clause, BSD-3-Clause, ISC, 0BSD, Unlicense, Zlib or BSL-1.0
licence, report a size of at most 2,000,000 KB, and whose default-branch head resolves. Of 161 candidates read in star
order, 56 were skipped for their licence and 5 for size. The default-branch head commit of each selected repository was
pinned. Five repositories whose topics name cryptography, TLS, SSH or security form a cryptography stratum; they stay in
the totals. The resulting manifest (SHA-256 \texttt{1816567b\ldots 2a31}) was hashed together with the protocol, the
selection script and the scanner binary before the first scan; the repositories are listed in
Appendix\nobreakspace\ref{app:manifest}. The corpus includes educational and list-style repositories because the rule admits them.

\paragraph{Scan.}
Each repository was fetched at its pinned commit with a depth-one clone and scanned once with the rule checks of jade-cli
0.8.1, the released command-line scanner of the JadeCheck action, run locally with no key, no upload and no network call.
The scanner skips dependency and build folders (for example \texttt{node\_modules}, \texttt{vendor}, \texttt{build},
\texttt{target}), binary files and files over 1.5 MB, and writes a CycloneDX 1.6 CBOM and a per-finding SARIF record. All 100
scans completed without error on 2026-12-18 (about 24 minutes of scan time in total on a shared two-core host; no paid compute).

\paragraph{Units and filters.}
A finding is one reported location of one algorithm in code, configuration or a key or certificate file. Library-level
dependency results (190) are counted separately and excluded. We report two views: all findings, and a primary view that
drops paths with a folder named for tests, examples, samples, demonstrations, documentation, benchmarks, mocks or
third-party code, and files named by common test conventions. The primary view is the main result; it removes 75\% of
findings. Algorithm families are assigned by fixed patterns: RSA; elliptic curve (ECDH, ECDSA, X25519, Ed25519 and named
curves); finite-field Diffie-Hellman; DSA; weak hashes (MD5, SHA-1, MD4); weak or legacy symmetric ciphers and modes (DES,
3DES, RC4, Blowfish, ECB); post-quantum algorithms; and other. The first four form the Shor-broken class.

\paragraph{Deadline inputs.}
The analysis date is 2026-12-18. The use class follows the scanner's usage label: key exchange or encryption is
confidentiality ($x = 10$ years), signature or certificate use is signature ($x = 5$ years), and any other or combined label
is treated as confidentiality ($x = 10$). Every finding has $y = 5$ years and $w = 1$, and the horizon band is
$z \in [10, 20]$ years with central value 15, the band also used for the illustration of Table\nobreakspace\ref{tab:example}. These are
illustrative planning inputs fixed before the scan, not forecasts or recommendations; three other settings are reported
for sensitivity. The hardware measurements do not set or move any of them.

\paragraph{Deviations from the plan and the protocol.}
The scan ran on 2026-12-18 rather than from 2026-12-29 as planned. Rust was left out because the scanner reads Rust
dependency manifests but not Rust source. The plan's per-finding judgement of $x$ and $y$ was replaced by the fixed values
above, and the precision check was added. The protocol named the CBOM evidence entry as the unit; because the CBOM caps
evidence at 200 locations per component, which truncated 732 locations of non-cryptographic random number use and
private key files (no Shor-class finding), we counted findings from the SARIF records of the same runs, which match the CBOM
wherever it is not truncated. The hybrid key exchange group X25519MLKEM768 matched no family pattern and is reported
separately as post-quantum or hybrid.

\paragraph{Ethics.}
The findings are uses of quantum-vulnerable or legacy algorithms in public code, not exploitable vulnerabilities, and no
undisclosed vulnerability is claimed. We report aggregates only and name no repository next to its findings; per-repository
results are not released.

\subsection{Corpus results}
\label{sec:corpusresults}

\paragraph{What was found.}
The scans reported 3,081 findings, 778 of them in the primary view, in 55 of the 100 repositories
(Table\nobreakspace\ref{tab:corpusfam}). Most were not Shor-class. Weak hashes were the most widespread family (292 primary findings
in 49 repositories), and the largest families overall were uses of non-cryptographic random number generators and private
key files, mostly in test, sample and fixture paths. In the primary view there were 106 Shor-class findings in 15
repositories: 76 elliptic curve (42 ECDH, 18 ECDSA, 15 X25519, 1 Ed25519), 28 RSA, one finite-field Diffie-Hellman and one
DSA. Where the RSA key size was stated it was 2048 bits (9), 3072 (2) or 4096 (3); keys of 512 and 1024 bits appeared only
in test paths. All 106 were in code. By use, 58 were key exchange, 38 signature,
1 encryption and 9 carried combined labels. Post-quantum or hybrid algorithms appeared in 7 primary findings in 3
repositories, next to classical ones.

\begin{table}[t]
\centering
\caption{Findings of the 100-repository scan by algorithm family (jade-cli 0.8.1 rule checks, pinned commits of
2026-12-18). ``Repos'' counts repositories with at least one finding of that family. Primary: test, example, sample,
documentation, benchmark and third-party paths removed. Aggregates only.}
\label{tab:corpusfam}
\small
\begin{tabularx}{\linewidth}{@{}Yrrrr@{}}
\toprule
 & \multicolumn{2}{c}{All findings} & \multicolumn{2}{c}{Primary view} \\
Family & Findings & Repos & Findings & Repos \\
\midrule
RSA & 135 & 21 & 28 & 10 \\
Elliptic curve (ECDH, ECDSA, X25519, Ed25519) & 306 & 17 & 76 & 7 \\
Finite-field Diffie-Hellman & 4 & 1 & 1 & 1 \\
DSA & 1 & 1 & 1 & 1 \\
\textit{Shor-broken class, total} & \textit{446} & \textit{26} & \textit{106} & \textit{15} \\
\midrule
Weak hash (SHA-1, MD5, MD4) & 446 & 55 & 292 & 49 \\
Weak or legacy symmetric (DES, 3DES, RC4, Blowfish, ECB) & 82 & 7 & 39 & 5 \\
TLS 1.0 or 1.1, classical TLS or SSH key exchange settings & 73 & 5 & 10 & 2 \\
Post-quantum or hybrid (ML-DSA-65, X25519MLKEM768) & 16 & 4 & 7 & 3 \\
Private key files & 532 & 15 & 50 & 7 \\
Non-cryptographic random number generator & 1,486 & 16 & 274 & 13 \\
\midrule
All findings & 3,081 & 64 & 778 & 55 \\
\bottomrule
\end{tabularx}
\end{table}

\paragraph{By language.}
Shor-class findings in the primary view were dominated by Go (79 of 106), followed by Java and Kotlin (10), C\# (9), Python
(4), TypeScript (2) and C and C++ (2); JavaScript files had none (Table\nobreakspace\ref{tab:corpuslang}). Weak hashes and legacy
ciphers were spread more evenly. Language here is that of the file, not the repository's bucket.

\begin{table}[t]
\centering
\caption{Primary-view findings by file language. ``Classically weak'': weak hashes and weak or legacy symmetric ciphers.
``Repos'': repositories with at least one Shor-class finding in that language.}
\label{tab:corpuslang}
\small
\begin{tabular}{@{}lrrrr@{}}
\toprule
Language & Findings & Shor-class & Classically weak & Repos (Shor-class) \\
\midrule
Python & 378 & 4 & 100 & 3 \\
Go & 127 & 79 & 43 & 3 \\
C and C++ & 92 & 2 & 90 & 1 \\
TypeScript & 49 & 2 & 47 & 2 \\
Java and Kotlin & 29 & 10 & 19 & 3 \\
JavaScript & 26 & 0 & 26 & 0 \\
C\# & 26 & 9 & 6 & 3 \\
Key or certificate files & 50 & 0 & 0 & 0 \\
Configuration & 1 & 0 & 0 & 0 \\
\midrule
Total & 778 & 106 & 331 & 15 \\
\bottomrule
\end{tabular}
\end{table}

\paragraph{Distribution across repositories.}
Findings were highly concentrated. Of the 100 repositories, 85 had no Shor-class finding in the primary view, 5 had one, 7
had two to five, 2 had six to twenty and one had 61, which is 58\% of the class. The five repositories with most Shor-class
findings held 85\% of them and the ten largest 95\%. The median repository had one finding of any kind. The cryptography
stratum (5 repositories) contributed 128 primary findings but only 2 of the 106 Shor-class ones; the rest came from general-purpose
software, and 101 of the 106 were calls to the standard cryptographic interfaces of Go, Java, .NET or Node.js. Including test and example paths raises the Shor-class count to 446 in 26 repositories, with a similar concentration (the five largest hold 75\%).

\paragraph{Deadlines.}
Because $x$ and $y$ are fixed per use class, the deadline takes only two values under the main inputs
(Table\nobreakspace\ref{tab:corpusdead}). The 68 confidentiality or unlabelled findings (64\%) have zero slack at the central horizon
and a start date of 2026-12-18, the analysis date, with $U = 0.5$; at the low end of the band their slack is $-5$ years. The
38 signature findings (36\%) have five years of slack, a start date of 2031-12-18 and $U = 0$. The share due within a policy
window therefore jumps from 64\% to 100\% between 2030 and 2035, and the mean urgency is 0.32. Including test and example
paths, the share due on the analysis date is 44\% (194 of 446), because test paths hold more signature uses. The
sensitivity rows show that a five-year shift of the horizon band or a three-year change in $y$ moves the whole class across
policy windows. These figures describe the inputs and the use mix of this corpus; they are not a measured risk and they do
not validate the score.

\begin{table}[t]
\centering
\caption{Shor-class findings in the primary view (106) by migration start date, analysis date 2026-12-18, $x$ = 10 years
(confidentiality) or 5 (signature), $w = 1$. Shares are cumulative. Inputs are illustrative, not forecasts.}
\label{tab:corpusdead}
\small
\begin{tabular}{@{}lrrrrr@{}}
\toprule
Inputs & By 2026-12-18 & By 2027-12-31 & By 2030-12-31 & By 2035-12-31 & Mean $U$ \\
\midrule
Main: $z \in [10, 20]$, $y = 5$ & 64\% & 64\% & 64\% & 100\% & 0.32 \\
$z \in [5, 15]$, $y = 5$ & 100\% & 100\% & 100\% & 100\% & 0.82 \\
$z \in [15, 30]$, $y = 5$ & 0\% & 0\% & 0\% & 64\% & 0.00 \\
$z \in [10, 20]$, $y = 3$ & 0\% & 0\% & 64\% & 100\% & 0.19 \\
$z \in [10, 20]$, $y = 8$ & 64\% & 64\% & 100\% & 100\% & 0.62 \\
\bottomrule
\end{tabular}
\end{table}

\paragraph{Precision check.}
A random sample of 50 primary findings, drawn with a seed fixed in the protocol, was labelled by reading the code at the
pinned commit. A finding counted as correct if the location really uses, selects, configures or implements the reported
algorithm. The labelling was done by a single annotator with AI assistance and was not independently reviewed. Of the 50,
47 were correct (94\%, Wilson 95\% interval 84\% to 98\%), including all 11 Shor-class and all 23 classically weak
findings in the sample. The three incorrect findings were a pure ML-KEM-768 key generation reported as the hybrid
X25519MLKEM768, an SSL 3.0 flag reported as TLS 1.0, and a random call inside a documentation example. Correct is not the
same as security relevant: of the 47 correct findings, 18 were plausibly security uses (two of them imposed by an external
protocol), 27 were not (for example MD5 or SHA-1 as cache keys or checksums, and random numbers for data sampling) and 2
were unclear. This estimates precision for this corpus only; recall was not measured.

\subsection{Illustration with hypothetical findings}

Table\nobreakspace\ref{tab:example} shows the arithmetic on four hypothetical findings with the same band.
Unlike the corpus, it varies $x$ and $y$ per finding, which is how the score is meant to be used when an owner can state
them.

\begin{table}[t]
\centering
\caption{Illustrative application to four hypothetical findings, analysis date 2026-12-18, band $z \in [10, 20]$ years
(central value 15), $w_i = 1$. All values are hypothetical.}
\label{tab:example}
\small
\begin{tabularx}{\linewidth}{>{\raggedright\arraybackslash}p{0.33\linewidth}rrcc>{\raggedright\arraybackslash}X}
\toprule
Finding (class) & $x$ & $y$ & Slack at $z = 10$, 15, 20 & $U$ & Start by (central $z$) \\
\midrule
RSA-2048 key transport, archived records (Shor) & 15 & 4 & $-9$, $-4$, $+1$ & 0.9 & already late \\
ECDSA P-256 firmware signing, long-lived devices (Shor) & 10 & 5 & $-5$, 0, $+5$ & 0.5 & 2026-12-18 \\
ECDH P-256 key exchange, session data (Shor) & 5 & 3 & $+2$, $+7$, $+12$ & 0.0 & 2033-12-18 \\
AES-128 data at rest (Grover) & 10 & 2 & not scored on $z$ & n.a. & review key length \\
\bottomrule
\end{tabularx}
\end{table}

\section{Discussion and limitations}
\label{sec:discussion}

\paragraph{One passing test and one paired comparison.}
The evidence for the anchor-scaled model v4 is one fresh, pre-registered pass on one day. Most test circuits were new
instances of structures already seen, and its pass depends on in-job anchor circuits rather than on calibration data alone.
On the two calm-day sessions that followed its design, rounds 4 and 5, the calibration-only model v3 was within 0.05 on 28
and 27 of 30 runs and v4 on 27 and 25, and in round 5 v3 won under the pre-registered rule. The one session in which v3
failed was a drift day, and no drift day occurred in a fresh test of v4. The study therefore leaves open whether anchors
improve forecasts when a processor drifts; showing it would need further pre-registered sessions that include drift days,
and the study's hardware budget is now nearly spent.

\paragraph{Calibration is not enough.}
The round-3 failure shows that a processor can perform worse than its published calibration implies, consistently within a
session. Any forecast that relies only on calibration data inherits that blind spot; a small number of anchor circuits run
in the same job is one way to measure it, at the cost of processor time and of no longer being a pure a priori prediction.
Round 5 shows a further cost: with only four anchors per processor, anchors that disagree with each other can move the
scale on a calm day and make the forecast worse than calibration alone.

\paragraph{Model interpretation.}
The coefficients of v3 and v4 are strongly correlated and should not be read as a physical error budget. In v4, for
example, the two-qubit coefficient fell to 0.00175 while the idle, single-qubit and readout terms grew.

\paragraph{Lost files.}
The loss of the v2 files means that two passing results cannot be checked by anyone, including us. We report them because
omitting them would bias the record, but we give them no weight in our conclusions.

\paragraph{Strength and limits of the signing.}
Pre-registration with hashes and post-quantum signatures makes later alteration of a frozen document detectable. The key
and the ledger are, however, held by the author, so the signatures establish integrity relative to that key, not an
independent timestamp. Depositing the hashes with a third party before a test would close that gap.

\paragraph{Scope.}
The circuits are textbook scale, two processors of one family were used, statistics are limited by a 300 second budget
(271 seconds used), each round has only 30 test runs,
compiled order-finding circuits embed knowledge of the answer, and the semi-classical and larger discrete logarithm
circuits produced chance-level output.

\paragraph{Corpus scan.}
The corpus is small and skewed towards the most starred projects of eight languages, and one repository holds more than
half of the Shor-class findings outside test paths, so the shares in Section\nobreakspace\ref{sec:corpusresults} describe this corpus
and should not be generalised. The scanner's rule checks see direct uses in supported languages; they miss cryptography
reached through configuration defaults, dependencies or protocols negotiated at run time, they do not read Rust source,
and they do not report modern symmetric ciphers, so nothing is said about Grover-class key lengths. Recall was not
measured. The precision check is a single-annotator, AI-assisted reading of 50 findings with a wide interval, and most
correct detections of weak hashes were not security uses. The path filter is a heuristic: a few test key files in folders
with other names passed it. The values of $x$, $y$ and $z$ are illustrative, every finding of one use class receives the
same deadline, and the corpus does not validate the deadline score.

\section{Conclusion}

On two current superconducting processors, textbook Grover and toy-cipher key search keep a clear signal up to a few
hundred two-qubit gates, while order finding and discrete logarithm circuits lose it much sooner. Predicting kernel success
before a run is possible on some days and fails on others: across four pre-registered tests, two passed, two failed, and one
passing model was lost. In a final paired round on a day without drift, the simpler calibration-only model was more
accurate than the anchor-scaled one that had passed before, so whether in-job anchors help when a processor drifts remains
an open question. These measurements say where hardware stands; they say nothing new about when RSA-2048 or 256-bit
elliptic curve keys could be attacked, which remains a question for fault-tolerant resource estimates. In a corpus of
100 popular repositories, Shor-class cryptography outside test paths was concentrated in a few projects, mostly key
exchange and signatures through standard libraries, and the migration deadlines it receives are set by the planning
inputs and the use mix rather than by anything measured on hardware. Paired with code-level inventories, the measurements
give migration planning a reproducible reference point next to a deadline that the user, not the hardware data, sets.

\section*{Data and code availability}
\JBQ{} will be released openly: the circuit builders, the analysis and scoring code, the pre-registration documents of
rounds 3 to 5 and their signatures, the signing public key, the sealed predictions and manifests, the raw counts, the
submitted circuits and the calibration snapshots of every run, and the recovered job records of 2026-12-04 to 2026-12-17.
For the corpus scan, the frozen protocol, the manifest of repositories and pinned commits (Appendix\nobreakspace\ref{app:manifest}),
the selection, scan and analysis scripts, the aggregate tables and the precision labels without repository names will be
included; per-repository findings will not be released. The intended licences are CC BY 4.0 for data and Apache-2.0 for
code. The public address will be given in a later version of
this preprint; until then the material is available from the author on request.

\section*{Conflict of interest}
The author is the founder of Hyperlative, which sells Jade, a commercial tool that produces code-level cryptographic
inventories. The study was carried out and funded by Hyperlative. The hardware measurements were collected for research
only and are not used in any commercial product, feature or score. The corpus scan in Section\nobreakspace\ref{sec:corpus} used the rule
checks of Hyperlative's jade-cli; the precision reported there is a single-annotator check of 50 findings from this
corpus, not a product accuracy claim, and this paper makes no other claim about the performance of any Hyperlative
product.

\section*{Use of AI tools}
Generative AI tools were used to assist with writing analysis code, running the study pipeline and the corpus scan,
labelling the precision sample of Section\nobreakspace\ref{sec:corpusresults} and drafting this manuscript.
The author reviewed the content and takes full responsibility for it.

\section*{Acknowledgements}
We acknowledge the use of IBM Quantum services for this work. The views expressed are those of the authors, and do not
reflect the official policy or position of IBM or the IBM Quantum team. In this paper we used \K{} and \F{}, which are IBM
Quantum Heron r2 processors \cite{ibmquantum}.

\bibliographystyle{unsrtnat}
\bibliography{refs}

@misc{gidney2025,
  author = {Craig Gidney},
  title = {How to factor 2048 bit {RSA} integers with less than a million noisy qubits},
  year = {2025},
  note = {arXiv:2505.15917}
}

@article{gidneyekera2021,
  author = {Craig Gidney and Martin Eker{\aa}},
  title = {How to factor 2048 bit {RSA} integers in 8 hours using 20 million noisy qubits},
  journal = {Quantum},
  volume = {5},
  pages = {433},
  year = {2021},
  doi = {10.22331/q-2021-04-15-433},
  note = {arXiv:1905.09749}
}

@misc{roetteler2017,
  author = {Martin Roetteler and Michael Naehrig and Krysta M. Svore and Kristin Lauter},
  title = {Quantum resource estimates for computing elliptic curve discrete logarithms},
  year = {2017},
  note = {arXiv:1706.06752}
}

@misc{haner2020,
  author = {Thomas H{\"a}ner and Samuel Jaques and Michael Naehrig and Martin Roetteler and Mathias Soeken},
  title = {Improved quantum circuits for elliptic curve discrete logarithms},
  year = {2020},
  note = {arXiv:2001.09580}
}

@misc{babbush2026,
  author = {Ryan Babbush and Adam Zalcman and Craig Gidney and Michael Broughton and Tanuj Khattar and Hartmut Neven and Thiago Bergamaschi and Justin Drake and Dan Boneh},
  title = {Securing elliptic curve cryptocurrencies against quantum vulnerabilities: resource estimates and mitigations},
  year = {2026},
  note = {arXiv:2603.28846}
}

@misc{luo2026,
  author = {Han Luo and Ziyi Yang and Jingquan Luo and Ziruo Wang and Yuexin Su and Xiaoming Sun and Lvzhou Li and Tongyang Li},
  title = {Quantum algorithm for elliptic curve discrete logarithms with space-efficient point addition},
  year = {2026},
  note = {arXiv:2607.13816}
}

@misc{chevignard2026,
  author = {Cl{\'e}mence Chevignard and Pierre-Alain Fouque and Andr{\'e} Schrottenloher},
  title = {Reducing the number of qubits in quantum discrete logarithms on elliptic curves},
  year = {2026},
  note = {Advances in Cryptology, EUROCRYPT 2026. Cryptology ePrint Archive, Paper 2026/280, revised 2026-06-04}
}

@misc{litinski2023,
  author = {Daniel Litinski},
  title = {How to compute a 256-bit elliptic curve private key with only 50 million {T}offoli gates},
  year = {2023},
  note = {arXiv:2306.08585}
}

@misc{grassl2015,
  author = {Markus Grassl and Brandon Langenberg and Martin Roetteler and Rainer Steinwandt},
  title = {Applying {G}rover's algorithm to {AES}: quantum resource estimates},
  year = {2015},
  note = {arXiv:1512.04965}
}

@misc{jaques2019,
  author = {Samuel Jaques and Michael Naehrig and Martin Roetteler and Fernando Virdia},
  title = {Implementing {G}rover oracles for quantum key search on {AES} and {LowMC}},
  year = {2019},
  note = {arXiv:1910.01700}
}

@article{shor1997,
  author = {Peter W. Shor},
  title = {Polynomial-time algorithms for prime factorization and discrete logarithms on a quantum computer},
  journal = {SIAM Journal on Computing},
  volume = {26},
  number = {5},
  year = {1997},
  doi = {10.1137/S0097539795293172},
  note = {arXiv:quant-ph/9508027}
}

@misc{grover1996,
  author = {Lov K. Grover},
  title = {A fast quantum mechanical algorithm for database search},
  year = {1996},
  note = {arXiv:quant-ph/9605043}
}

@article{vandersypen2001,
  author = {Lieven M. K. Vandersypen and Matthias Steffen and Gregory Breyta and Costantino S. Yannoni and Mark H. Sherwood and Isaac L. Chuang},
  title = {Experimental realization of {S}hor's quantum factoring algorithm using nuclear magnetic resonance},
  journal = {Nature},
  volume = {414},
  year = {2001},
  doi = {10.1038/414883a},
  note = {arXiv:quant-ph/0112176}
}

@article{lucero2012,
  author = {Erik Lucero and others},
  title = {Computing prime factors with a {J}osephson phase qubit quantum processor},
  journal = {Nature Physics},
  volume = {8},
  year = {2012},
  doi = {10.1038/nphys2385},
  note = {arXiv:1202.5707}
}

@article{monz2016,
  author = {Thomas Monz and Daniel Nigg and Esteban A. Martinez and Matthias F. Brandl and Philipp Schindler and others},
  title = {Realization of a scalable {S}hor algorithm},
  journal = {Science},
  volume = {351},
  year = {2016},
  doi = {10.1126/science.aad9480},
  note = {arXiv:1507.08852}
}

@article{martinlopez2012,
  author = {Enrique Mart{\'\i}n-L{\'o}pez and Anthony Laing and Thomas Lawson and Roberto Alvarez and Xiao-Qi Zhou and Jeremy L. O'Brien},
  title = {Experimental realization of {S}hor's quantum factoring algorithm using qubit recycling},
  journal = {Nature Photonics},
  volume = {6},
  year = {2012},
  doi = {10.1038/nphoton.2012.259},
  note = {arXiv:1111.4147}
}

@article{skosana2021,
  author = {Unathi Skosana and Mark Tame},
  title = {Demonstration of {S}hor's factoring algorithm for {$N = 21$} on {IBM} quantum processors},
  journal = {Scientific Reports},
  volume = {11},
  pages = {16599},
  year = {2021},
  doi = {10.1038/s41598-021-95973-w},
  note = {arXiv:2103.13855}
}

@article{amico2019,
  author = {Mirko Amico and Zain H. Saleem and Muir Kumph},
  title = {Experimental study of {S}hor's factoring algorithm using the {IBM} {Q} {E}xperience},
  journal = {Physical Review A},
  volume = {100},
  pages = {012305},
  year = {2019},
  doi = {10.1103/PhysRevA.100.012305},
  note = {arXiv:1903.00768}
}

@article{smolin2013,
  author = {John A. Smolin and Graeme Smith and Alexander Vargo},
  title = {Oversimplifying quantum factoring},
  journal = {Nature},
  volume = {499},
  year = {2013},
  doi = {10.1038/nature12290},
  note = {arXiv:1301.7007, posted as ``Pretending to factor large numbers on a quantum computer''}
}

@article{corcoles2021,
  author = {Antonio D. C{\'o}rcoles and Maika Takita and Ken Inoue and Scott Lekuch and Zlatko K. Minev and Jerry M. Chow and Jay M. Gambetta},
  title = {Exploiting dynamic quantum circuits in a quantum algorithm with superconducting qubits},
  journal = {Physical Review Letters},
  volume = {127},
  pages = {100501},
  year = {2021},
  doi = {10.1103/PhysRevLett.127.100501},
  note = {arXiv:2102.01682}
}

@misc{yang2026,
  author = {Qingxin Yang and Stefano Markidis},
  title = {When noisy quantum order finding remains recoverable for {S}hor's algorithm},
  year = {2026},
  note = {arXiv:2605.16074}
}

@misc{tippeconnic2025,
  author = {Steve Tippeconnic},
  title = {Breaking a 5-bit elliptic curve key using a 133-qubit quantum computer},
  year = {2025},
  note = {arXiv:2507.10592}
}

@misc{kim2026,
  author = {Taebong Kim and Youngsik Hong and Minsik Kim and Sunyoung Choi and Jaewon Jang and Junghoon Shin and Minseo Kim},
  title = {Quantum cryptanalysis on {IBM} quantum hardware: extending {E}ven-{M}ansour period recovery from {$N = 4$} to {$N = 10$}},
  year = {2026},
  note = {arXiv:2607.18340}
}

@article{figgatt2017,
  author = {Caroline Figgatt and Dmitri Maslov and Kevin A. Landsman and Norbert M. Linke and Shantanu Debnath and Christopher Monroe},
  title = {Complete 3-qubit {G}rover search on a programmable quantum computer},
  journal = {Nature Communications},
  volume = {8},
  pages = {1918},
  year = {2017},
  doi = {10.1038/s41467-017-01904-7},
  note = {arXiv:1703.10535}
}

@article{zhang2021,
  author = {Kun Zhang and Pooja Rao and Kwangmin Yu and Hyunkyung Lim and Vladimir Korepin},
  title = {Implementation of efficient quantum search algorithms on {NISQ} computers},
  journal = {Quantum Information Processing},
  volume = {20},
  pages = {233},
  year = {2021},
  doi = {10.1007/s11128-021-03165-2},
  note = {arXiv:2102.01783}
}

@misc{pokharel2022,
  author = {Bibek Pokharel and Daniel A. Lidar},
  title = {Better-than-classical {G}rover search via quantum error detection and suppression},
  year = {2022},
  note = {arXiv:2211.04543}
}

@misc{tenev2026,
  author = {Tihomir G. Tenev and Nayden P. Nedev and Nikolay V. Vitanov},
  title = {Improvement of performance of {G}rover's algorithm on three generations of {H}eron family {IBM} {QPU}s without and with topological dynamical decoupling},
  year = {2026},
  note = {arXiv:2604.23228}
}

@article{lubinski2023,
  author = {Thomas Lubinski and Sonika Johri and Paul Varosy and Jeremiah Coleman and Luning Zhao and Jason Necaise and Charles H. Baldwin and Karl Mayer and Timothy Proctor},
  title = {Application-oriented performance benchmarks for quantum computing},
  journal = {IEEE Transactions on Quantum Engineering},
  volume = {4},
  year = {2023},
  doi = {10.1109/TQE.2023.3253761},
  note = {arXiv:2110.03137}
}

@article{proctor2022,
  author = {Timothy Proctor and Kenneth Rudinger and Kevin Young and Erik Nielsen and Robin Blume-Kohout},
  title = {Measuring the capabilities of quantum computers},
  journal = {Nature Physics},
  volume = {18},
  year = {2022},
  doi = {10.1038/s41567-021-01409-7},
  note = {arXiv:2008.11294}
}

@article{cross2019,
  author = {Andrew W. Cross and Lev S. Bishop and Sarah Sheldon and Paul D. Nation and Jay M. Gambetta},
  title = {Validating quantum computers using randomized model circuits},
  journal = {Physical Review A},
  volume = {100},
  pages = {032328},
  year = {2019},
  doi = {10.1103/PhysRevA.100.032328},
  note = {arXiv:1811.12926}
}

@misc{mosca2015,
  author = {Michele Mosca},
  title = {Cybersecurity in an era with quantum computers: will we be ready?},
  year = {2015},
  note = {Cryptology ePrint Archive, Paper 2015/1075}
}

@article{mosca2018,
  author = {Michele Mosca},
  title = {Cybersecurity in an era with quantum computers: will we be ready?},
  journal = {IEEE Security \& Privacy},
  volume = {16},
  number = {5},
  year = {2018},
  doi = {10.1109/MSP.2018.3761723}
}

@misc{sevilla2020,
  author = {Jaime Sevilla and C. Jess Riedel},
  title = {Forecasting timelines of quantum computing},
  year = {2020},
  note = {arXiv:2009.05045}
}

@misc{gheorghiu2019,
  author = {Vlad Gheorghiu and Michele Mosca},
  title = {Benchmarking the quantum cryptanalysis of symmetric, public-key and hash-based cryptographic schemes},
  year = {2019},
  note = {arXiv:1902.02332}
}

@misc{shaw2026,
  author = {Animesh Shaw},
  title = {Quantum-safe code auditing: {LLM}-assisted static analysis and quantum-aware risk scoring for post-quantum cryptography migration},
  year = {2026},
  note = {arXiv:2604.00560}
}

@article{grigaliunas2025,
  author = {{\v S}ar{\=u}nas Grigali{\=u}nas and Rasa Br{\=u}zgien{\.e}},
  title = {Towards a unified quantum risk assessment},
  journal = {Electronics},
  volume = {14},
  number = {17},
  pages = {3338},
  year = {2025},
  doi = {10.3390/electronics14173338}
}

@article{baradziej2026,
  author = {Simon Baradziej},
  title = {Mosca's inequality revisited: a systematic review of quantum risk-timing models after the 2025 and 2026 reductions in quantum resource estimates},
  journal = {Frontiers in Computer Science},
  volume = {8},
  pages = {1914634},
  year = {2026},
  doi = {10.3389/fcomp.2026.1914634}
}

@misc{ecma424,
  author = {{Ecma International}},
  title = {{ECMA-424}: {CycloneDX} bill of materials specification},
  year = {2025},
  note = {2nd edition, December 2025},
  howpublished = {\url{https://ecma-international.org/publications-and-standards/standards/ecma-424/}}
}

@techreport{fips204,
  author = {{National Institute of Standards and Technology}},
  title = {Module-lattice-based digital signature standard},
  institution = {National Institute of Standards and Technology},
  type = {Federal Information Processing Standards Publication},
  number = {FIPS 204},
  year = {2024},
  doi = {10.6028/NIST.FIPS.204}
}

@article{wilson1927,
  author = {Edwin B. Wilson},
  title = {Probable inference, the law of succession, and statistical inference},
  journal = {Journal of the American Statistical Association},
  volume = {22},
  number = {158},
  year = {1927},
  doi = {10.1080/01621459.1927.10502953}
}

@article{nosek2018,
  author = {Brian A. Nosek and Charles R. Ebersole and Alexander C. DeHaven and David T. Mellor},
  title = {The preregistration revolution},
  journal = {Proceedings of the National Academy of Sciences},
  volume = {115},
  number = {11},
  year = {2018},
  doi = {10.1073/pnas.1708274114}
}

@misc{qiskit2024,
  author = {Ali Javadi-Abhari and Matthew Treinish and Kevin Krsulich and Christopher J. Wood and Jake Lishman and Julien Gacon and Simon Martiel and Paul D. Nation and Lev S. Bishop and Andrew W. Cross and Blake R. Johnson and Jay M. Gambetta},
  title = {Quantum computing with {Q}iskit},
  year = {2024},
  note = {arXiv:2405.08810}
}

@misc{ibmquantum,
  author = {{IBM Quantum}},
  title = {{IBM} {Q}uantum},
  year = {2026},
  howpublished = {\url{https://quantum.cloud.ibm.com/}}
}

@inproceedings{hazhirpasand2020,
  author    = {Hazhirpasand, Mohammadreza and Ghafari, Mohammad and Nierstrasz, Oscar},
  title     = {Java Cryptography Uses in the Wild},
  booktitle = {Proceedings of the 14th ACM/IEEE International Symposium on Empirical Software Engineering and Measurement (ESEM)},
  year      = {2020},
  doi       = {10.1145/3382494.3422166},
  note      = {arXiv:2009.01101}
}

@inproceedings{egele2013,
  author    = {Egele, Manuel and Brumley, David and Fratantonio, Yanick and Kruegel, Christopher},
  title     = {An Empirical Study of Cryptographic Misuse in {Android} Applications},
  booktitle = {Proceedings of the 2013 ACM SIGSAC Conference on Computer and Communications Security (CCS)},
  pages     = {73},
  year      = {2013},
  doi       = {10.1145/2508859.2516693}
}

\appendix
\section{Corpus manifest}
\label{app:manifest}
The 100 repositories of Section\nobreakspace\ref{sec:corpus}, in star order within each language bucket. The selection rule and
the protocol and manifest hashes are given in Section\nobreakspace\ref{sec:corpus}. The table lists no findings.

{\scriptsize
\begin{longtable}{@{}rllll@{}}
\caption{Corpus manifest (selection snapshot 2026-12-18 18:04 IST; manifest SHA-256 \texttt{1816567b\ldots 2a31}). Commits are the first 12 hexadecimal digits of the pinned SHA. $\ast$: cryptography stratum by topic. No per-repository findings are reported.}\label{tab:manifest}\\
\toprule
No. & Repository & Bucket & Licence & Commit \\
\midrule
\endfirsthead
\toprule
No. & Repository & Bucket & Licence & Commit \\
\midrule
\endhead
\bottomrule
\endfoot
1 & \texttt{public-apis/public-apis} & Python & MIT & \texttt{aadbc8c1ca99} \\
2 & \texttt{practical-tutorials/project-based-learning} & Python & MIT & \texttt{76b54ca2269b} \\
3 & \texttt{TheAlgorithms/Python} & Python & MIT & \texttt{9059f70e80e3} \\
4 & \texttt{yt-dlp/yt-dlp} & Python & Unlicense & \texttt{c5fa3f291456} \\
5 & \texttt{microsoft/markitdown} & Python & MIT & \texttt{3ad018d01cdd} \\
6 & \texttt{huggingface/transformers} & Python & Apache-2.0 & \texttt{60758eb3a90f} \\
7 & \texttt{nextlevelbuilder/ui-ux-pro-max-skill} & Python & MIT & \texttt{33026f90ac8b} \\
8 & \texttt{Graphify-Labs/graphify} & Python & Apache-2.0 & \texttt{05849b4d4fca} \\
9 & \texttt{langflow-ai/langflow} & Python & MIT & \texttt{28adacade959} \\
10 & \texttt{github/spec-kit} & Python & MIT & \texttt{ef49c03881f7} \\
11 & \texttt{langchain-ai/langchain} & Python & MIT & \texttt{b2b14f505549} \\
12 & \texttt{harry0703/MoneyPrinterTurbo} & Python & MIT & \texttt{5b2e32d0079b} \\
13 & \texttt{Shubhamsaboo/awesome-llm-apps} & Python & Apache-2.0 & \texttt{6930837675b2} \\
14 & \texttt{NationalSecurityAgency/ghidra} & Java & Apache-2.0 & \texttt{795a61181304} \\
15 & \texttt{macrozheng/mall} & Java & Apache-2.0 & \texttt{dcaa93b31503} \\
16 & \texttt{spring-projects/spring-boot} & Java & Apache-2.0 & \texttt{3b8ef95bb4d1} \\
17 & \texttt{TheAlgorithms/Java} & Java & MIT & \texttt{c7d5c35745ec} \\
18 & \texttt{kdn251/interviews} & Java & MIT & \texttt{03fdcb2703ce} \\
19 & \texttt{spring-projects/spring-framework} & Java & Apache-2.0 & \texttt{2a1f9c1703c7} \\
20 & \texttt{dbeaver/dbeaver} & Java & Apache-2.0 & \texttt{4939132779bb} \\
21 & \texttt{skylot/jadx} & Java & Apache-2.0 & \texttt{63356dd4742b} \\
22 & \texttt{google/guava} & Java & Apache-2.0 & \texttt{2a9e835fa9e1} \\
23 & \texttt{jeecgboot/JeecgBoot} & Java & Apache-2.0 & \texttt{909c80430912} \\
24 & \texttt{ReactiveX/RxJava} & Java & Apache-2.0 & \texttt{2be8ac040b3f} \\
25 & \texttt{lysine-dev/retrofit} & Java & Apache-2.0 & \texttt{83c289313688} \\
26 & \texttt{apache/dubbo} & Java & Apache-2.0 & \texttt{1aa92a9cc8bf} \\
27 & \texttt{avelino/awesome-go} & Go & MIT & \texttt{4faeab423b9b} \\
28 & \texttt{ollama/ollama} & Go & MIT & \texttt{f15458bf6768} \\
29 & \texttt{golang/go} & Go & BSD-3-Clause & \texttt{e787277d0b3c} \\
30 & \texttt{kubernetes/kubernetes} & Go & Apache-2.0 & \texttt{8dbc06f6559e} \\
31 & \texttt{JuliusBrussee/caveman} & Go & Apache-2.0 & \texttt{c5fea1e0b4f1} \\
32 & \texttt{fatedier/frp} & Go & Apache-2.0 & \texttt{c05d14aa566b} \\
33 & \texttt{infiniflow/ragflow} & Go & Apache-2.0 & \texttt{d9f3af7d028f} \\
34 & \texttt{gohugoio/hugo} & Go & Apache-2.0 & \texttt{f61f6a322558} \\
35 & \texttt{gin-gonic/gin} & Go & MIT & \texttt{c46982bef4e6} \\
36 & \texttt{junegunn/fzf} & Go & MIT & \texttt{d6d20a38bdd8} \\
37 & \texttt{jesseduffield/lazygit} & Go & MIT & \texttt{99cdc2113388} \\
38 & \texttt{caddyserver/caddy}$^{\ast}$ & Go & Apache-2.0 & \texttt{23ef0d17ecbf} \\
39 & \texttt{nektos/act} & Go & MIT & \texttt{9ae6f10002ba} \\
40 & \texttt{affaan-m/ECC} & JavaScript & MIT & \texttt{41ce70bdc4b7} \\
41 & \texttt{react/react} & JavaScript & MIT & \texttt{e1dc39a000fd} \\
42 & \texttt{DietrichGebert/ponytail} & JavaScript & MIT & \texttt{c01848810e99} \\
43 & \texttt{trekhleb/javascript-algorithms} & JavaScript & MIT & \texttt{85293e3e2b88} \\
44 & \texttt{twbs/bootstrap} & JavaScript & MIT & \texttt{6258ed42f4e6} \\
45 & \texttt{Snailclimb/JavaGuide} & JavaScript & Apache-2.0 & \texttt{fa20ae6e4fab} \\
46 & \texttt{airbnb/javascript} & JavaScript & MIT & \texttt{8ed19247bef1} \\
47 & \texttt{Leonxlnx/taste-skill} & JavaScript & MIT & \texttt{bada7b70eb0c} \\
48 & \texttt{addyosmani/agent-skills} & JavaScript & MIT & \texttt{57d90c8b288b} \\
49 & \texttt{mrdoob/three.js} & JavaScript & MIT & \texttt{9f3bbb0ea8a4} \\
50 & \texttt{tt-a1i/archify} & JavaScript & Apache-2.0 & \texttt{37d174b93361} \\
51 & \texttt{axios/axios} & JavaScript & MIT & \texttt{d0b4227ce75f} \\
52 & \texttt{react/create-react-app} & JavaScript & MIT & \texttt{6254386531d2} \\
53 & \texttt{morluto/rea}$^{\ast}$ & TypeScript & MIT & \texttt{e02b7b990304} \\
54 & \texttt{freeCodeCamp/freeCodeCamp} & TypeScript & BSD-3-Clause & \texttt{6fd0f4ca0044} \\
55 & \texttt{deepseek-ai/deepseek-harness} & TypeScript & MIT & \texttt{9e7a0955611d} \\
56 & \texttt{vuejs/vue} & TypeScript & MIT & \texttt{9e8870794008} \\
57 & \texttt{microsoft/vscode} & TypeScript & MIT & \texttt{5b980bb517d9} \\
58 & \texttt{iptv-org/iptv} & TypeScript & Unlicense & \texttt{f43b6eba8686} \\
59 & \texttt{garrytan/gstack} & TypeScript & MIT & \texttt{4b9f09c0a368} \\
60 & \texttt{yangshun/tech-interview-handbook} & TypeScript & MIT & \texttt{96e46e72bb6a} \\
61 & \texttt{excalidraw/excalidraw} & TypeScript & MIT & \texttt{69172518099d} \\
62 & \texttt{shadcn-ui/ui} & TypeScript & MIT & \texttt{b19754fa65a9} \\
63 & \texttt{earendil-works/pi} & TypeScript & MIT & \texttt{50a5e0fd15a9} \\
64 & \texttt{TauricResearch/TradingAgents} & TypeScript & Apache-2.0 & \texttt{1d94c9c3a815} \\
65 & \texttt{Genymobile/scrcpy} & C & Apache-2.0 & \texttt{3d624f8bab12} \\
66 & \texttt{microsoft/PowerToys} & C & MIT & \texttt{59825077695e} \\
67 & \texttt{JustVugg/colibri} & C & Apache-2.0 & \texttt{3f367b9bd0b4} \\
68 & \texttt{tmux/tmux} & C & ISC & \texttt{116132783d3e} \\
69 & \texttt{DeusData/codebase-memory-mcp} & C & MIT & \texttt{275607995fcb} \\
70 & \texttt{php/php-src} & C & BSD-3-Clause & \texttt{1afed14cc738} \\
71 & \texttt{raysan5/raylib} & C & Zlib & \texttt{2b48faf0e3e8} \\
72 & \texttt{nginx/nginx}$^{\ast}$ & C & BSD-2-Clause & \texttt{b4cf1d277be3} \\
73 & \texttt{openssl/openssl}$^{\ast}$ & C & Apache-2.0 & \texttt{3288865622d8} \\
74 & \texttt{cfenollosa/os-tutorial} & C & BSD-3-Clause & \texttt{8002382ee56f} \\
75 & \texttt{asmvik/yabai} & C & MIT & \texttt{b96339d1f8c2} \\
76 & \texttt{ValdikSS/GoodbyeDPI} & C & Apache-2.0 & \texttt{f593a276f9ec} \\
77 & \texttt{tensorflow/tensorflow} & C++ & Apache-2.0 & \texttt{4dec85543919} \\
78 & \texttt{ggml-org/llama.cpp} & C++ & MIT & \texttt{ef5421c58de4} \\
79 & \texttt{react/react-native} & C++ & MIT & \texttt{ac388fb1ff39} \\
80 & \texttt{electron/electron} & C++ & MIT & \texttt{a433d84d42cf} \\
81 & \texttt{microsoft/terminal} & C++ & MIT & \texttt{f444741976fd} \\
82 & \texttt{bitcoin/bitcoin}$^{\ast}$ & C++ & MIT & \texttt{8889a69ded31} \\
83 & \texttt{opencv/opencv} & C++ & Apache-2.0 & \texttt{7c255ac05dcf} \\
84 & \texttt{tesseract-ocr/tesseract} & C++ & Apache-2.0 & \texttt{a58c27828704} \\
85 & \texttt{ocornut/imgui} & C++ & MIT & \texttt{8dde375683ce} \\
86 & \texttt{nomic-ai/gpt4all} & C++ & MIT & \texttt{b666d16db5ae} \\
87 & \texttt{Niko1221/Strata} & C++ & MIT & \texttt{eb6613fa60b2} \\
88 & \texttt{ggml-org/whisper.cpp} & C++ & MIT & \texttt{c331e9ca30b5} \\
89 & \texttt{PowerShell/PowerShell} & C\# & MIT & \texttt{b7de1cb06e1e} \\
90 & \texttt{files-community/Files} & C\# & MIT & \texttt{9fc5c3cb2f62} \\
91 & \texttt{dotnet/aspnetcore} & C\# & MIT & \texttt{6092cd3b5e4e} \\
92 & \texttt{KnifeLemon/Filee} & C\# & MIT & \texttt{47c7a5e3d13c} \\
93 & \texttt{iOfficeAI/OfficeCLI} & C\# & Apache-2.0 & \texttt{b7f745c47e59} \\
94 & \texttt{k1tbyte/Wand-Enhancer} & C\# & Apache-2.0 & \texttt{e8aecad4f9ea} \\
95 & \texttt{DevToys-app/DevToys} & C\# & MIT & \texttt{2dbbc8aa5949} \\
96 & \texttt{AvaloniaUI/Avalonia} & C\# & MIT & \texttt{5aa006cc04bb} \\
97 & \texttt{microsoft/calculator} & C\# & MIT & \texttt{e6b8a4e94b5a} \\
98 & \texttt{microsoft/semantic-kernel} & C\# & MIT & \texttt{bb8903df3d99} \\
99 & \texttt{Devolutions/UniGetUI} & C\# & MIT & \texttt{b4120db84e9d} \\
100 & \texttt{icsharpcode/ILSpy} & C\# & MIT & \texttt{fd8145aba289} \\
\end{longtable}

}

\end{document}